\documentclass{article}

\PassOptionsToPackage{numbers, sort&compress}{natbib}

\usepackage[preprint]{neurips_2026}
\makeatletter
\renewcommand{\@noticestring}{Machine Learning and the Physical Sciences Workshop (ML4PS 2026).}
\makeatother

\usepackage[utf8]{inputenc}
\usepackage[T1]{fontenc}
\usepackage{hyperref}
\usepackage{url}
\usepackage{booktabs}
\usepackage{graphicx}
\usepackage{amsmath}
\usepackage{amsfonts}
\usepackage{amssymb}
\usepackage{bm}
\usepackage{mathrsfs}
\usepackage{upgreek}
\usepackage{nicefrac}
\usepackage{microtype}
\usepackage{xcolor}
\newcommand{\bfx}{\ensuremath{\mathbf{x}}}
\newcommand{\bfz}{\ensuremath{\mathbf{z}}}
\newcommand{\bfv}{\ensuremath{\mathbf{v}}}
\newcommand{\bfn}{\ensuremath{\mathbf{n}}}

\newcommand{\bfr}{\ensuremath{\mathbf{r}}}

\newcommand{\bfmu}{\ensuremath{\bm{\upmu}}}

\newcommand{\bfD}{\ensuremath{\mathbf{D}}}

\newcommand{\bfQ}{\ensuremath{\mathbf{Q}}}
\newcommand{\bfR}{\ensuremath{\mathbf{R}}}
\newcommand{\bfM}{\ensuremath{\mathbf{M}}}
\newcommand{\bfeta}{\ensuremath{\bm{\upeta}}}

\newcommand{\bmk}{\ensuremath{\bm{k}}}

\definecolor{linkpurple}{RGB}{90,45,150}

\hypersetup{
  colorlinks=true,
  linkcolor=linkpurple,
  citecolor=linkpurple,
  urlcolor=linkpurple
}

\title{Probabilistic Reconstruction of Cosmic Fields from Galaxy Point-Cloud Data}

\author{%
  Oleg Savchenko\thanks{Now at The Oskar Klein Centre, Stockholm University, Sweden; \texttt{oleh.savchenko@fysik.su.se}.} \\
  GRAPPA Institute \\
  University of Amsterdam, The Netherlands \\
  \texttt{o.savchenko@uva.nl} \\
  \And
  Yannick Wishaupt \\
  GRAPPA Institute \\
  University of Amsterdam, The Netherlands \\
  \texttt{y.wishaupt@hotmail.com} \\
  \And
  Christoph Weniger \\
  GRAPPA Institute \\
  University of Amsterdam, The Netherlands \\
  \texttt{c.weniger@uva.nl} \\
}

\begin{document}

\maketitle

\begin{abstract}
Reconstructing cosmic fields from large-scale structure data is a key problem in cosmology, and it becomes especially challenging on small scales, where nonlinear evolution, baryonic effects, and the discreteness of galaxy catalogs make explicit likelihood modeling difficult. We present a simulation-based method for probabilistic field reconstruction from sparse galaxy point-cloud data that is applicable to general non-differentiable simulators. The method combines graph neural network embeddings of the input galaxy catalog with a structured Gaussian neural posterior model, enabling efficient training and sampling while yielding a tractable approximation to the posterior over dark matter field initial conditions (ICs). We validate the method on simulated galaxy catalogs by comparing the resulting samples with the true underlying ICs using field-level comparisons, summary statistics, and resimulation-based consistency checks. Our results show that the method recovers the dominant structure of the ICs and reconstructs the corresponding present-day dark matter field with good fidelity, making it a promising step toward probabilistic reconstruction from sparse galaxy catalogs.
\end{abstract}

\section{Introduction}

A major problem in cosmological data analysis is field reconstruction: inferring spatial fields, such as the dark matter (DM) density, from observations such as large-scale structure (LSS) galaxy catalogs~\cite{Leclercq:2025ywu}. 
Such reconstructed maps enable a wide range of applications, including building a digital twin of the Universe~\cite{McAlpine:2025uzh}, estimation of the Local Group mass distribution~\cite{Wempe:2026eyz}, peculiar velocity reconstruction for expansion rate measurements~\cite{Stiskalek:2025xaw}, and cross-correlations with complementary probes such as CMB lensing and the kinetic Sunyaev--Zel'dovich effect~\cite{Zhou:2023fey, Stiskalek:2026jcw}.

This problem is challenging because the inference is extremely high-dimensional, the data are noisy and incomplete, and the mapping from galaxies to the underlying matter field is complex and nonlinear~\cite{Beyond-2pt:2024mqz, CosmoVerseNetwork:2025alb, munchmeyer2024computationalcosmology}. It is especially demanding for current and future generations of surveys, whose new information increasingly lies on small, nonlinear scales where baryonic physics, galaxy formation, and discreteness effects become important~\cite{Beyond-2pt:2024mqz, kurki-suonio2025galaxysurveycosmology}.

On such small scales, galaxy catalogs are naturally represented as point-cloud data: discrete objects in space with associated attributes such as mass or velocity. Gridding these catalogs into a mesh representation can introduce artifacts, bias the reconstruction, and discard information contained in the point-cloud structure~\cite{Ting:2025jdo, Krywonos:2025isr}. At the same time, these discreteness and point-cloud effects are difficult to capture in an explicit, differentiable field-level likelihood~\cite{Leclercq:2025ywu}. This makes explicit-likelihood, gradient-based inference, such as Hamiltonian Monte Carlo (HMC) approaches~\cite{Jasche2013, Jasche:2018oym, Kostic:2022vok, Simon:2025gwa}, difficult to apply at the scales where much of the information resides.

In this work, we introduce a simulation-based inference (SBI; see~\cite{Cranmer:2019eaq, Destiler:2025sbi, Dax:2026qsm} for reviews) approach to probabilistic field reconstruction directly from galaxy point-cloud data. The key idea is to use a graph neural network (GNN) to encode the discrete catalog while learning a structured Gaussian neural posterior estimation (GNPE) model for the DM initial conditions (ICs) defined on a grid. This avoids the need to write down an explicit small-scale galaxy likelihood or differentiate through the simulator, while retaining efficient training and sampling through a structured precision matrix. We demonstrate the method on synthetic point-cloud galaxy catalogs and assess the reconstructions with field-level comparisons, summary statistics, and resimulation-based checks.

\paragraph{Related work.}
Traditional approaches to field-level inference in cosmology typically rely on explicit likelihoods and gradient-based inference~\cite{Jasche2013, Jasche:2018oym, Doeser:2023yzv, Wempe:2024rfj, Simon:2025gwa}. Machine learning approaches have produced point estimates~\cite{Bottema:2025vww, Doeser:2025wcb, Parker:2025mtg, Dong:2026wpn}, while generative models have also been widely explored for conditional probabilistic field-level reconstruction~\cite{Schanz:2023uzg, Park:2023ync, Ono:2024jhn, Sabti:2024jff, Bourdin:2024zyj, Rigo:2025zru, Chen:2025wdy, Horowitz:2025rke, Moriwaki:2026mia} and, in particular, IC inference~\cite{Modi:2022pzm, Legin:2023jxc, List:2023jwo, Savchenko:2024zyt, Savchenko:2025jzs, cuesta-lazaro2024stochastic_interpolants, 2026kddm.conf11153I}. In parallel, GNNs applied to galaxy point-cloud data have found a broad range of applications, including parameter inference~\cite{Villanueva-Domingo:2022rvn, deSanti:2023zzn, Makinen:2022jsc} and field-level surrogates~\cite{Wu:2023exg, Cuesta-Lazaro:2023zuk, Onutu:2025mpy}. 
Closest to our work, Refs.~\cite{Kvasiuk:2024kwe, Krywonos:2025isr, Barthe-Gold:2025yab} trained GNNs for conditional field reconstruction from point clouds, but focused on smooth point estimates (e.g., posterior means or medians) of final fields rather than probabilistic point-cloud-to-IC-field reconstruction, which recover limited small-scale field morphology.

\section{Method}

\paragraph{Problem formulation.}
Observed galaxy catalogs $\mathcal{G}$ are biased tracers of the underlying DM \mbox{field $\bfx$}~\cite{Desjacques:2016bnm, dodelson2025modern, munchmeyer2024computationalcosmology}. This field has a highly nontrivial cosmic web structure shaped by nonlinear evolution over billions of years, making principled inference of the posterior $p(\bfx \mid \mathcal{G})$ extremely challenging. However, the same structure evolved from statistically simple initial conditions $\bfz$, which are described to very high accuracy by a Gaussian random field (GRF) with a nearly scale-invariant power spectrum~\cite{Planck:2018vyg, Desjacques:2016bnm}. This yields a tractable Gaussian prior for the ICs, $p(\bfz)=\mathcal{N}(\mathbf{0},(\bfQ^{\rm P})^{-1})$. The precision matrix $\bfQ^{\rm P}$ is diagonal in Fourier space, $\bfQ^{\rm P}=\mathcal{F}^{\dagger}\bfD^{\rm P}\mathcal{F}$, with $\bfD^{\rm P}_{kk}=1/P(k)$ set by the linear matter power spectrum at the IC redshift. We can therefore formulate reconstruction as inference of the posterior
$p(\bfz \mid \mathcal{G})$ over the ICs given the observed galaxy catalog $\mathcal{G}$:
\begin{equation}
    p(\bfz \mid \mathcal{G})
    =
    \frac{p(\mathcal{G} \mid \bfz)\, p(\bfz)}{p(\mathcal{G})} \, .
    \label{eq:bayes-theorem}
\end{equation}
In regions well constrained by the data, the posterior is driven by the likelihood $p(\mathcal{G} \mid \bfz)$, while in unconstrained regions it is dominated by the known prior $p(\bfz)$.
Posterior samples $\bfz_{\rm sample} \sim p(\bfz \mid \mathcal{G}_{\rm obs})$ can then be evolved through the forward model $f(\cdot)$ to obtain plausible realizations of the present-day DM field $\bfx_{\rm resim}$ constrained by the observed galaxy catalog $\mathcal{G}_{\rm obs}$.

\begin{figure}[t]
    \centering
    \includegraphics[width=\linewidth]{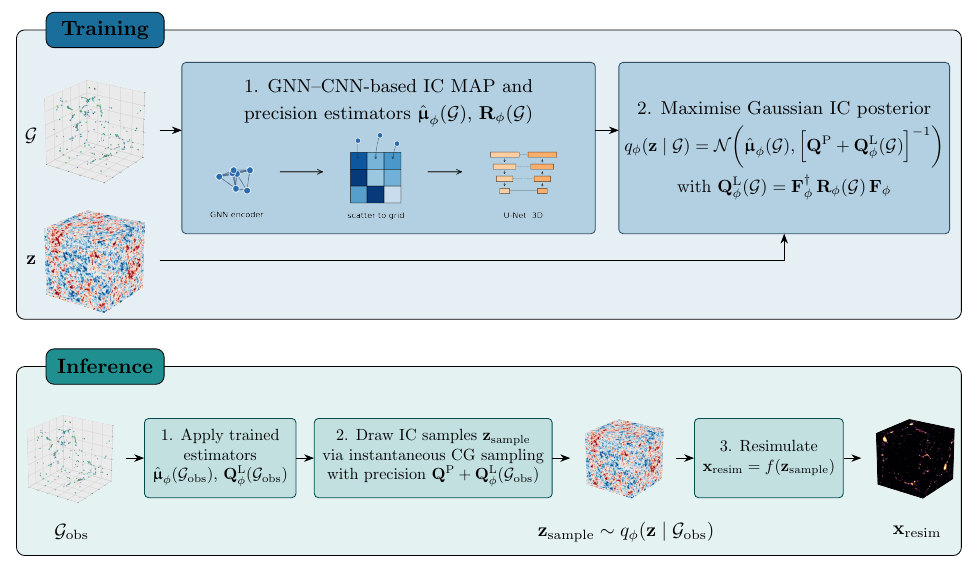}
    \caption{Overview of the 3D point-cloud GNPE training and inference pipelines. GNN--CNN estimators map galaxy catalogs $\mathcal{G}$ to grid-based DM IC field representations $\bfz$, learning the MAP reconstruction $\hat{\bfmu}_{\phi}(\mathcal{G})$ and likelihood precision $\bfQ^{\rm L}_{\phi}(\mathcal{G})$ that define an approximate Gaussian posterior over ICs for generating constrained IC samples $\bfz_{\rm sample}$ and their final-field resimulations $\bfx_{\rm resim}$.}
    \label{fig:method-diagram}
\end{figure}

\paragraph{Training dataset.}
We generate $N_{\rm sim}=2000$ tuples $\{(\bfz_i, \bfx_i, \mathcal{G}_i)\}_{i=1}^{N_{\rm sim}}$ of DM ICs $\bfz_i$ (redshift $z=127$) and present-day overdensity fields $\bfx_i$, together with the corresponding halo occupation distribution (HOD) galaxy catalogs $\mathcal{G}_i$ using the \texttt{Quijote}-based~\cite{2020ApJS..250....2V} $N$-body emulator~\cite{Jamieson:2022lqc, Jamieson:2024fsp, jamieson2025jax_nbody} with the fiducial \texttt{Quijote} cosmology, a box size of $250\,{\rm Mpc}/h$, $128^3$ particles, and $64^3$ grid for the fields ($64^3$ ICs obtained by a spherical Fourier cut at $k_{\rm Nyq}\approx0.8\,h\,{\rm Mpc}^{-1}$), friends-of-friends halo finding implemented in \texttt{nbodykit}~\cite{Hand:2017pqn} (linking length $b=0.2$, $\geq20$ particles, i.e.\ $M_{\rm h}\gtrsim1.3\times10^{13}\,h^{-1}M_\odot$), and an HOD model~\cite{Zheng:2007zg} (fixed parameters: $\log M_{\rm min}=13.0$, $\sigma_{\log M}=0.2$, $\log M_0=13.1$, $\log M_1=14.3$, $\alpha=0.75$, with $M$ in $h^{-1}M_\odot$), resulting in $\sim\!7500$ galaxies in a typical catalog.

\paragraph{SBI model.}
Instead of trying to model the data likelihood in its full complexity, we adopt an approach based on 
expanding the log-likelihood $\log p(\mathcal{G} \mid \bfz)$ as a function of the inferred IC field $\bfz$ up to a quadratic order around its maximum, with expansion coefficients $c_\phi(\mathcal{G}), \hat{\bfz}_\phi(\mathcal{G})$, and $\bfQ_\phi^{\rm L}(\mathcal{G})$:
\begin{equation}
\label{eq:likelihood}
    \log q_\phi(\mathcal{G} \mid \bfz) = c_\phi(\mathcal{G}) - \frac12 (\bfz - \hat{\bfz}_\phi(\mathcal{G}))^T \cdot \bfQ_\phi^{\rm L} (\mathcal{G}) \cdot (\bfz- \hat{\bfz}_\phi(\mathcal{G})) + ... \, .
\end{equation}
Keeping only the quadratic term gives a Laplace approximation to the likelihood, whose catalog-dependent coefficients are learned from simulations in an amortized way. Combined with the Gaussian prior, this yields the Gaussian neural posterior estimation (GNPE) model~(see \cite{Savchenko:2024zyt, Savchenko:2025jzs})
\begin{equation}
\label{eq:gnpe}
q_\phi(\bfz \mid \mathcal{G})
=
\mathcal{N}\!\left(
\hat{\bfmu}_\phi(\mathcal{G}),
\left[\bfQ^{\rm P}+\bfQ_\phi^{\rm L}(\mathcal{G})\right]^{-1}
\right),
\end{equation}
with two trainable components: the MAP estimator $\hat{\bfmu}_\phi(\mathcal{G})$, which provides a deterministic reconstruction of the ICs, and the likelihood precision $\bfQ_\phi^{\rm L}(\mathcal{G})$, which encodes the uncertainty structure around this estimate. 

We parameterize both components with two independent copies of the GNN--CNN architecture of \cite{Kvasiuk:2024kwe, Krywonos:2025isr}, denoted by ${\rm NN}_{\mathbf{\bfmu}}(\mathcal{G})$ and ${\rm NN}_{\bfR}(\mathcal{G})$ ($\approx1.8$M parameters each). Each network embeds the galaxy point cloud using positions for graph construction and optional node features (e.g., host-halo mass or velocity) with three message-passing layers (128/64-dimensional node/edge embeddings, sum/max/mean aggregation), scatters the resulting per-galaxy scalar to a grid with a learned distance-dependent kernel, and applies a periodic 3D residual U-Net (three resolution levels, 16--128 channels) to predict field-level quantities (we use $r_{\rm link} = 20\,{\rm Mpc}/h$ for graph construction and a $2$-cell $r_{\rm link} = 7.8\,{\rm Mpc}/h$ for scatter-to-grid; in the results shown, only $\log_{10}$ host-halo masses are used as node features). The GNN thus aggregates information over $\sim\!60\,{\rm Mpc}/h$, while the U-Net receptive field nominally spans the whole box. For a schematic overview of the method, see \autoref{fig:method-diagram}.

Learning a full dense likelihood precision on the 3D grid is infeasible at high resolutions, so we use a structured precision operator that mixes Fourier-space and real-space representations~\footnote{An alternative similar parametrization we have tried is $\bfQ_\phi^{\rm L}(\mathcal{G}) = \bfR_{\phi}(\mathcal{G})\,\mathbf F_{\phi}\,\bfR_{\phi}(\mathcal{G})$, with similar results.},
\begin{equation}
\label{Q_like}
\bfQ_\phi^{\rm L}(\mathcal{G})
=
\mathbf F_{\phi}^\dagger
\, \bfR_{\phi}(\mathcal{G}) \,
\mathbf F_{\phi}.
\end{equation}
Here, $\mathbf F_{\phi} = \mathcal{F}^{\dagger} \bfD_{\phi} \mathcal{F}$ with $\bfD_{\phi}$ diagonal in Fourier space and shared across simulations, while $\bfR_{\phi}(\mathcal{G})={\rm NN}_{\bfR}(\mathcal{G})$ is a catalog-dependent real-space modulation, enabling tractable inference with spatially varying uncertainty; see \autoref{app:wiener-filter} for further motivation and an analogy with Wiener filtering. Positivity is ensured by a softplus output activation of ${\rm NN}_{\bfR}$ and by parameterizing $\bfD_\phi=\exp(\bm\alpha_\phi)$. Compared to our previous work~\cite{Savchenko:2024zyt, Savchenko:2025jzs}, which used a catalog-independent, Fourier-diagonal likelihood precision on gridded inputs, the main novelties are (i) a catalog-dependent likelihood precision with real-space modulation, which captures spatially varying uncertainty, together with fast training and sampling methods for it, and (ii) a GNN embedding that operates directly on galaxy point clouds.

\paragraph{Loss function and training.}
The standard NPE loss \cite{papamakarios_npe, 2025AnRSA..12..311Z} for our Gaussian posterior approximation ansatz~\autoref{eq:gnpe} yields
\begin{equation}
\label{loss}
    \mathcal{L} = \frac12 \sum_{i=1}^{N_{\rm b}} \left\{(\bfz_i - \hat{\bfmu}_\phi(\mathcal{G}_i))^T \cdot \bfQ_{\phi}(\mathcal{G}_i) \cdot (\bfz_i - \hat{\bfmu}_\phi(\mathcal{G}_i))
    - \log \det (\bfQ_{\phi}(\mathcal{G}_i)) \right\}, 
\end{equation}
where $N_{\rm b}$ is the batch size and $\bfQ_{\phi}(\mathcal{G}_i) = \bfQ^{\rm P} + \bfQ_{\phi}^{\rm L} (\mathcal{G}_i)$. For the log-determinant term, we rewrite it as trace-log and compute its gradients with respect to the model parameters $\phi$ using Hutchinson probes $\bfv_i \sim p_{\bfv}(\bfv)$~\cite{Hutchinson01011990} and conjugate gradient (CG) solves,
$\nabla_\phi \mathcal{L}_{\log\det}
\approx -\frac12\sum_i \bfv_i^T\bfQ_\phi(\mathcal{G}_i)^{-1}[\nabla_\phi\bfQ_\phi(\mathcal{G}_i)]\bfv_i$,
detaching the CG solution from the computational graph (similar stopped-CG surrogate gradient procedures are used in Refs.~\cite{huang2021, caterini2021, wenger2022}). We use a single Rademacher probe per catalog and unpreconditioned CG with relative residual tolerance $10^{-10}$, which converges in $\sim\!50$ iterations (at most $\sim\!120$). For validation and training diagnostics, we also estimate the log-determinant value using a degree-$64$ Chebyshev approximation of $\log\bfQ_\phi$~\cite{2015arXiv150306394H} with $30$ Rademacher probes and conservative spectral bounds from the structured precision factorization.

We implement the full pipeline in \texttt{PyTorch}~\cite{Paszke:2019xhz}. We train the model for $50$ epochs with an $80\%/10\%/10\%$ train-validation-test split, using an \texttt{AdamW} optimizer, a \texttt{ReduceLROnPlateau} scheduler (initial learning rate $5 \times 10^{-3}$, $0.5$ decay factor, patience of $3$ epochs), and a batch size of $N_{\rm b}=4$. Training takes \mbox{$\sim 5$ hours} on a single \texttt{NVIDIA A100} GPU. We pretrain for $5$ epochs with only the quadratic loss term in \autoref{loss}, updating only ${\rm NN}_{\bfmu}$ while keeping $\bfQ_\phi^{\rm L}$ fixed at initialization, to stabilize the training.

\begin{figure}[t]
    \centering
    \includegraphics[width=\linewidth]{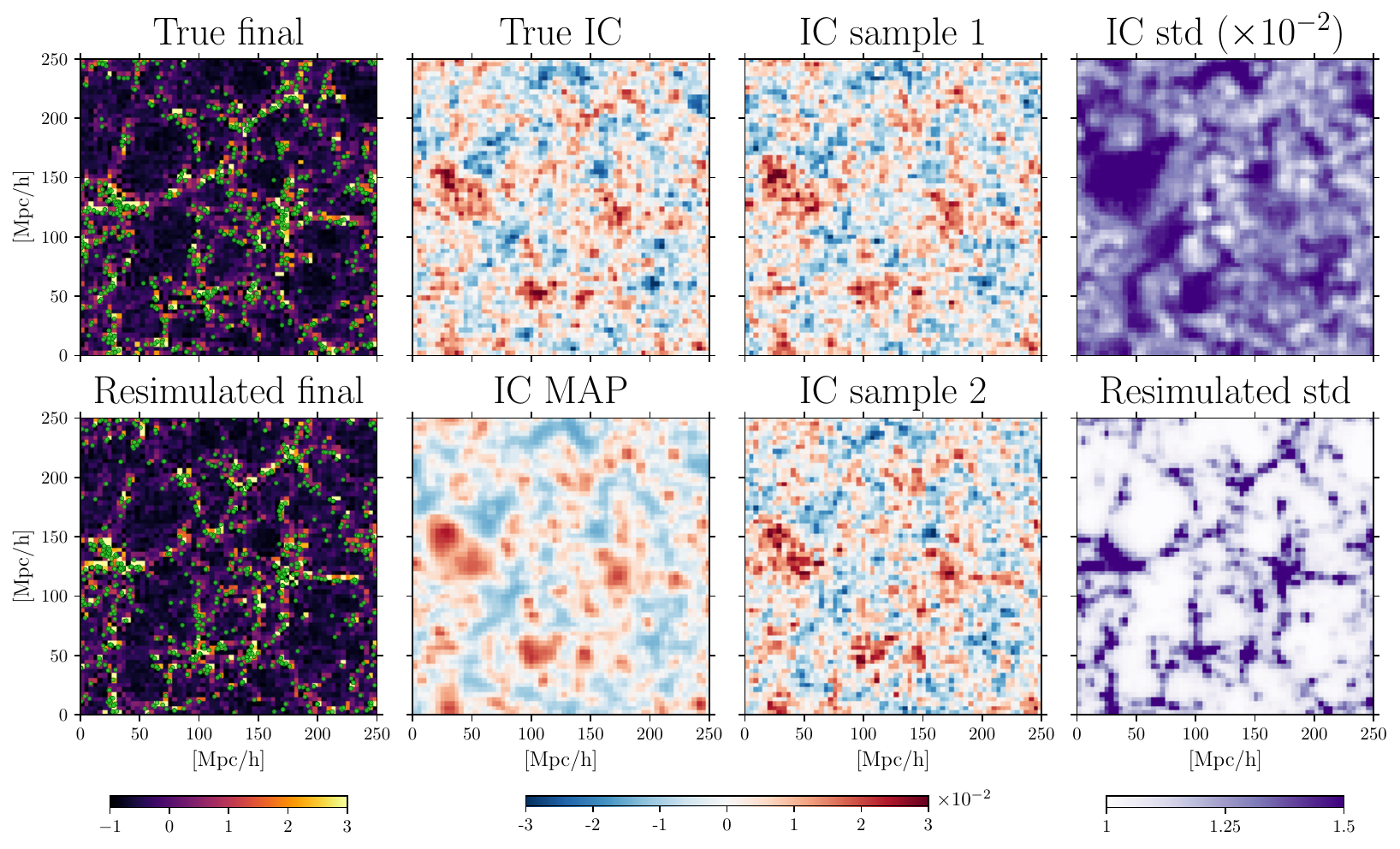}
    \caption{Given an observed 3D galaxy point cloud $\mathcal{G}_{\rm obs}$ (\textit{upper left, green dots}), the GNPE model produces the IC MAP estimate $\bfz_{\rm MAP} = \hat{\bfmu}_\phi(\mathcal{G}_{\rm obs})$ and samples $\bfz_{\rm sample}$ defined on a $64^3$ grid (\textit{center}), which can then be resimulated forward to obtain constrained realizations of the unobserved present-day DM field $\bfx_{\rm resim}$ (\textit{bottom left}). \textit{Rightmost column:} IC sample and resimulation standard deviations show spatially varying uncertainty set by $\bfQ_\phi(\mathcal{G}_{\rm obs})$. All slices are averaged over $31.25\,{\rm Mpc}/h$ slabs.} 
    \label{fig:samples}
\end{figure}

\paragraph{Sampling.}
Sampling from \autoref{eq:gnpe} is nontrivial because the prior and likelihood precision operators are diagonal in different bases (see~\cite{2020arXiv201001510V, 1991ApJ...380L...5H, Wandelt:2003uk, NIPS2010_d09bf415}). However, since
$\bfQ_\phi(\mathcal{G})=\bfQ^{\rm P}+\bfQ_\phi^{\rm L}(\mathcal{G})$, we can draw
$\bfeta\sim\mathcal{N}(\mathbf 0,\bfQ_\phi)$ by independently drawing samples with covariances $\bfQ^{\rm P}$ and $\bfQ_\phi^{\rm L}(\mathcal{G})$ and summing them. We then CG-solve $\bfQ_\phi\bfr=\bfeta$ (unpreconditioned, relative residual tolerance $10^{-6}$; $\sim\!40$ iterations for a batch of $10^3$ samples) to get $\bfr\sim\mathcal{N}(\mathbf 0,\bfQ_\phi^{-1})$, and set
\begin{equation}
\hat{\bfmu}_{\phi}(\mathcal{G})={\rm NN}_{\bfmu}(\mathcal{G}),
\qquad
\bfr=\bfQ_\phi^{-1}\bfeta
\sim
\mathcal{N}(\mathbf 0,\bfQ_\phi^{-1}),
\qquad
\bfz_{\rm sample}
=
\hat{\bfmu}_\phi(\mathcal{G})+\bfr .
\end{equation}
A batched CG implementation enables extremely fast parallelized sampling in this way, with $\sim 10^3$ samples per second on a single GPU for our $64^3$ grid. 

\section{Results}

To assess the reconstruction of the ICs and present-day DM field, we draw $1000$ samples from the approximate posterior for held-out test catalogs and compare them with the corresponding ground-truth fields. \autoref{fig:samples} shows IC samples for one such test catalog, their resimulated final fields, and the corresponding sample standard deviations. We observe that the samples recover the dominant structures of both the ICs and final fields. We further compare summary statistics of reconstructed and true fields: \autoref{fig:summary-1pt} shows the one-point PDFs of the ICs, while \autoref{fig:summary-2pt} and \autoref{fig:summary-bispectra} show the two- and three-point statistics, respectively (see \autoref{app:summary-stats} for details). The close agreement indicates that the method captures the key statistical properties of the underlying cosmic fields, with minor deviations, such as a $\lesssim 10\%$ excess in the small-scale resimulated power spectrum, reflecting limitations of the GNPE approximation. We further test the calibration of the posterior uncertainty for the same catalog (\autoref{fig:calibration}): the predicted uncertainty tracks the true reconstruction error to within $\sim\!1\%$ across galaxy environments, while modes at $k\approx0.1$--$0.4\,h/{\rm Mpc}$ are mildly overconfident, with posterior standard deviations underestimated by~$\lesssim20\%$. Results for other held-out test catalogs are qualitatively similar.

\section{Conclusion}

We presented an amortized simulation-based framework for cosmological field-level inference directly from galaxy point-cloud data. It is designed for small scales, where catalog sparsity and discreteness, together with nonlinear evolution, make explicit likelihood modeling difficult, while gridded representations can introduce artifacts or discard point-cloud information. Overall, our results suggest that probabilistic generative models with GNN point-cloud embeddings provide a promising route toward posterior inference for high-dimensional cosmological field reconstruction problems.

Future work includes incorporating more realistic forward models (e.g., through hydrodynamical simulations such as \texttt{CAMELS}~\cite{Genel:2026omx}) and scaling to higher resolutions and smaller scales. Observational effects such as redshift-space distortions, light-cone effects, masking, and selection biases can be included directly in the simulator without changing the inference framework. More expressive generative models, including flow matching and diffusion, may improve reconstruction fidelity, 
and benchmarking against HMC-like methods where feasible will test the robustness of our results~\cite{Doeser:2026gnj}. Active learning and sequential SBI strategies could reduce simulation costs and improve inference precision, while joint field-and-parameter inference would extend the framework and enable tighter field-level parameter constraints.



\bibliographystyle{JHEP_2p1}
\bibliography{references}

\newpage
\appendix

\section{Wiener filter interpretation} \label{app:wiener-filter}

The Wiener filter (WF) gives the exact posterior distribution for the underlying GRF signal $\bfz$ in the case of a linear forward model and Gaussian noise~\cite{Leclercq:2025ywu}: for $\bfx = \bfM \bfz + \bfn$ with $\bfn \sim \mathcal{N}(0, (\bfQ^{\rm N})^{-1})$
\begin{equation}
\label{wiener}
\bfz \sim \mathcal{N}\!\left(\bfmu(\bfx), (\bfQ^{\rm WF})^{-1}\right),
\quad
\bfQ^{\rm WF} = \bfQ^{\rm P} + \bfM^\dagger \bfQ^{\rm N} \bfM,
\quad
\bfmu(\bfx) = \left(\bfQ^{\rm WF}\right)^{-1} \bfM^\dagger \bfQ^{\rm N}\bfx .
\end{equation}
Comparing the underlying Gaussian data likelihood
\begin{equation}
\label{expansion}
    p(\bfx \mid \bfz) \propto 
    \exp\left\{- \frac12 (\bfz - \bfM^{-1} \bfx)^\dagger \cdot \, \bfM^\dagger \bfQ^{\rm N} \bfM \, \cdot (\bfz - \bfM^{-1} \bfx)\right\} \, ,
\end{equation}
with the Laplace likelihood approximation~\autoref{eq:likelihood} in the case of our highly nonlinear forward model, we see that the GNPE model can be interpreted as a nonlinear generalization of the Wiener filter, where the linear inverse $\bfM^{-1}$ is replaced by a flexible learned nonlinear neural MLE estimator $\hat{\bfz}_\phi(\mathcal{G})$, and the effective precision operator $\bfQ^{\rm L}$ does not have the fixed form $\bfM^\dagger \bfQ^{\rm N} \bfM$, but is learned from the data. However, because the cosmological forward model is most naturally represented in Fourier space, while the observational stochastic effects naturally live in real (pixel) space, this WF expression $\bfM^\dagger \bfQ^{\rm N} \bfM$ motivates us to parametrize the precision in the form of \autoref{Q_like}, combining Fourier- and real-space representations in that order.

\section{Summary statistics comparison} \label{app:summary-stats}

\begin{figure}[htbp]
    \centering
    \includegraphics[width=0.55\linewidth]{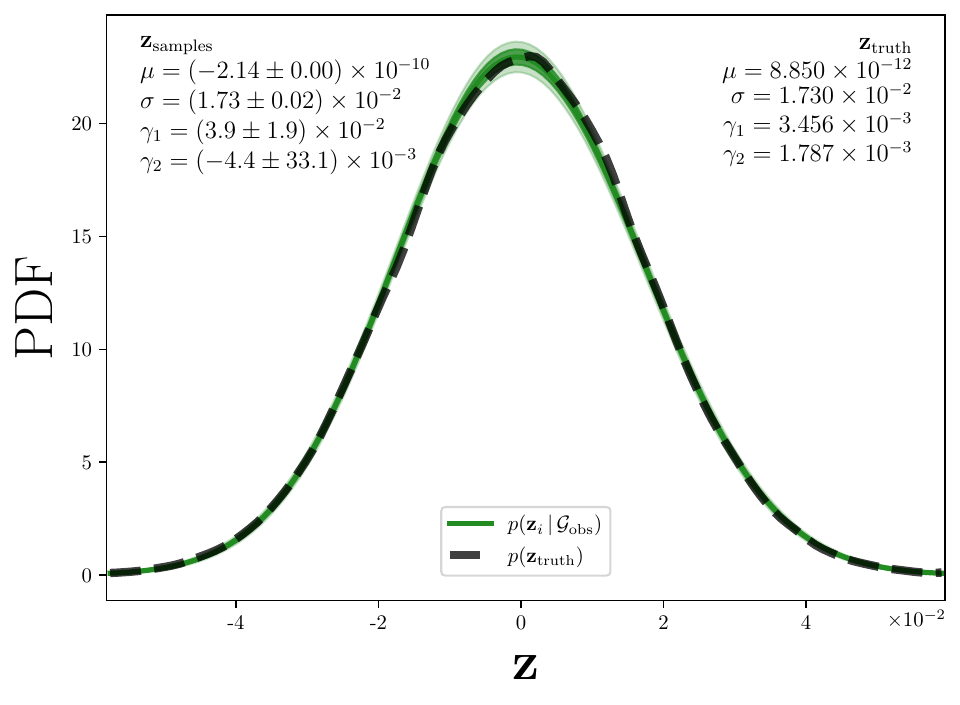}
    \caption{One-point distributions of the inferred IC samples and ground-truth IC field. The reconstructed samples are approximately Gaussian and reproduce the ground-truth variance.}
    \label{fig:summary-1pt}
\end{figure}

\begin{figure}[htbp]
    \centering
    \includegraphics[width=\linewidth]{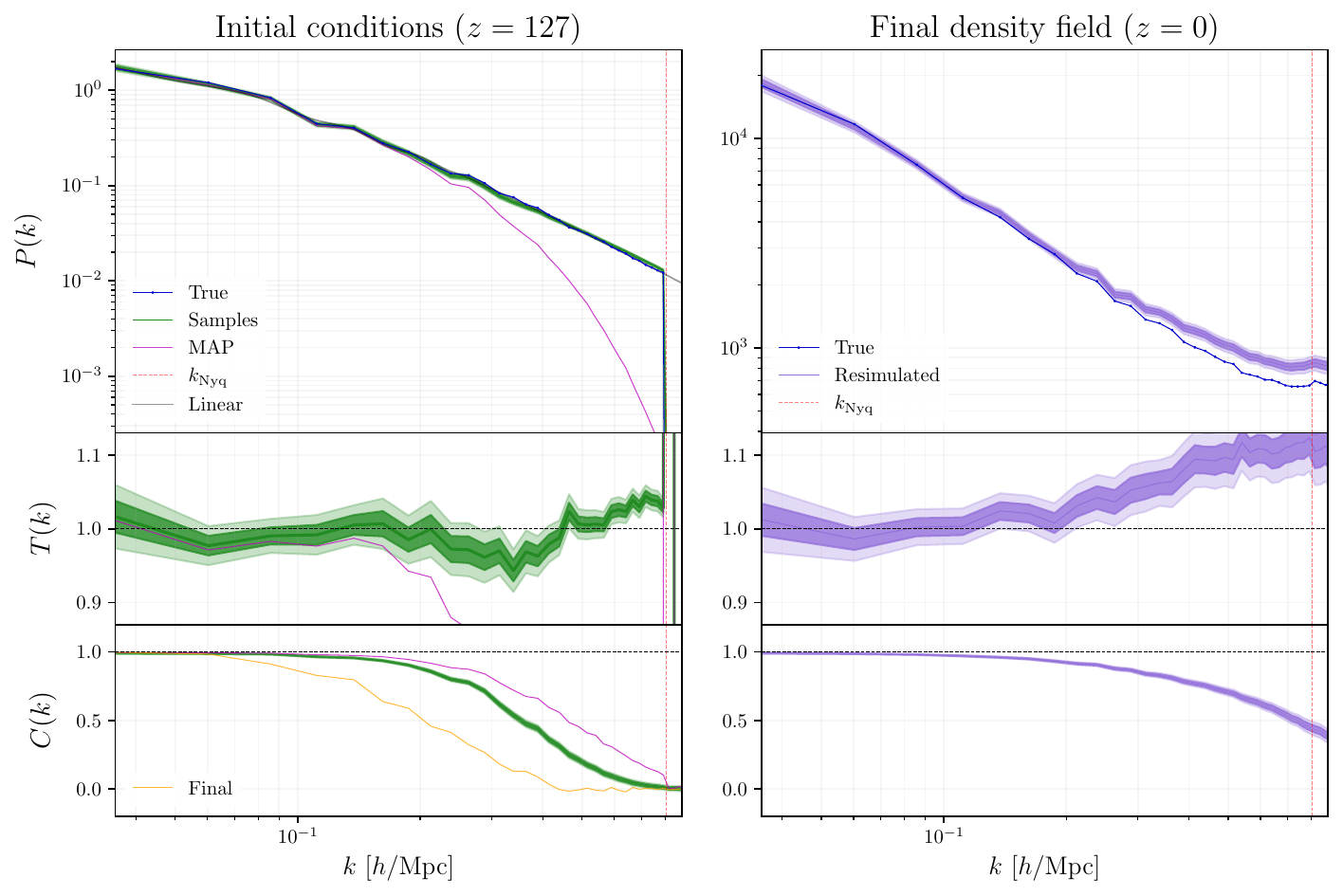}
    \caption{Two-point summary statistics for reconstructed IC samples and their resimulations, compared with the corresponding ground-truth fields. Shaded regions indicate the $1\sigma$ and $2\sigma$ sample variance of the reconstructed fields. We observe $|T(k)-1| \lesssim 0.1$ and $C(k) \gtrsim 0.7$ for $k \lesssim 0.3\,h/{\rm Mpc}$ ($z=127$) and $k \lesssim 0.5\,h/{\rm Mpc}$ ($z=0$), indicating good amplitude recovery and phase coherence. For reference, the yellow ``final'' curve shows $C_{\rm final, IC}(k)$; its lower correlation demonstrates recovery of IC information beyond that retained in the final field. The small-scale $\sim\!10\%$ deviation of the final-field transfer function reflects limitations of the GNPE approximation.}
    \label{fig:summary-2pt}
\end{figure}

To characterize the one-point distribution of the inferred ICs, we report the mean $\mu$, standard deviation $\sigma$, skewness $\gamma_1 = \langle(z-\mu)^3\rangle/\sigma^3$, and excess kurtosis $\gamma_2 = \langle(z-\mu)^4\rangle/\sigma^4 - 3$ of the approximate posterior samples (\autoref{fig:summary-1pt}). For two-point statistics, we use the transfer function $T_{ab}(k)$ and cross-correlation coefficient $C_{ab}(k)$,
\begin{equation}
    T_{ab}(k) = \sqrt{\frac{P_a(k)}{P_b(k)}},
    \qquad
    C_{ab}(k) = \frac{P_{ab}(k)}{\sqrt{P_a(k)P_b(k)}} ,
\end{equation}
where $P_{a, b}(k)$ and $P_{a b}(k)$ are the auto- and cross-power spectra of fields $a$, $b$ (\autoref{fig:summary-2pt}). 

\begin{figure}[htbp]
    \centering
    \includegraphics[width=\linewidth]{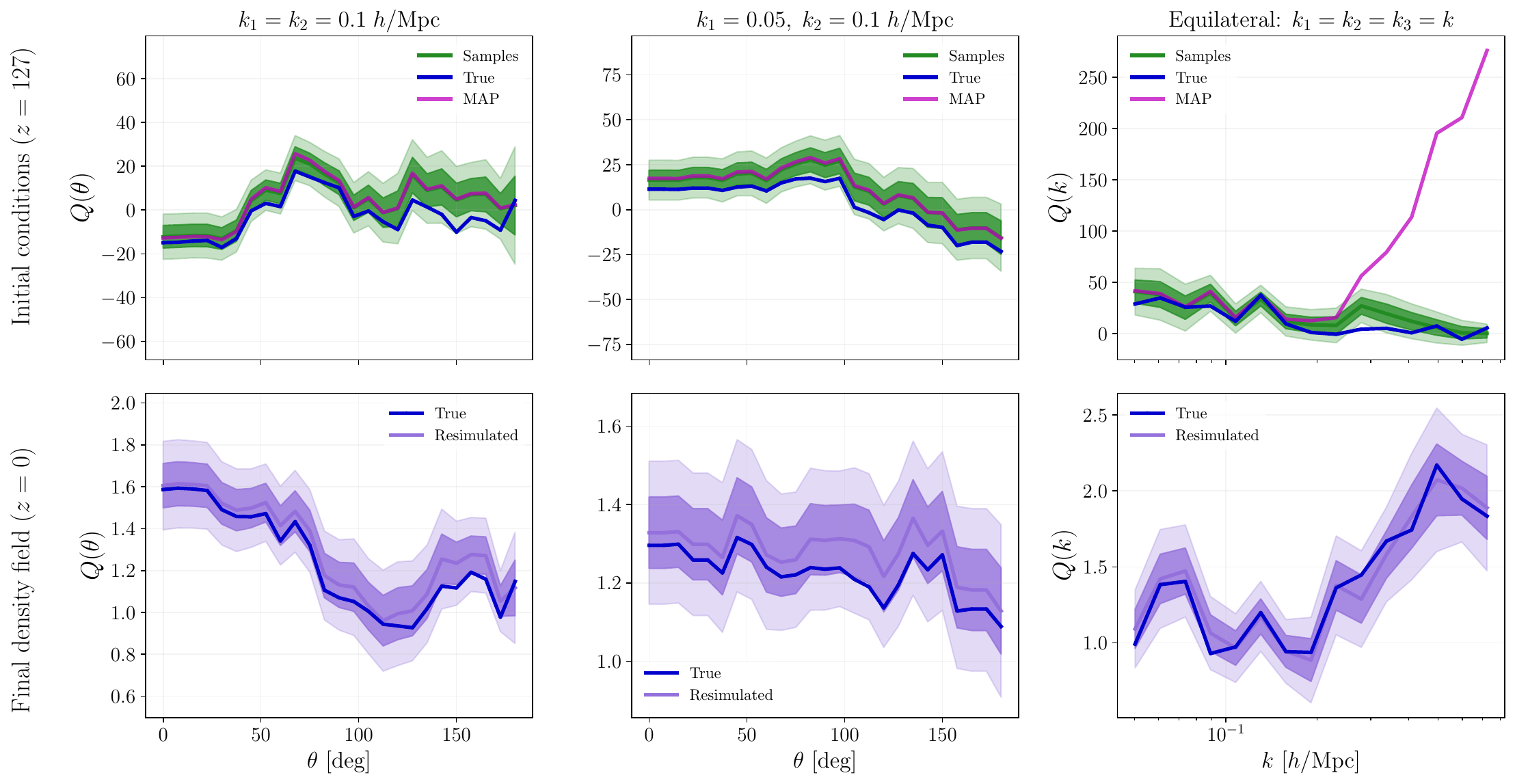}
    \caption{Reduced bispectra of reconstructed IC samples and their resimulated final fields for three triangle configurations: two isosceles and one equilateral. Shaded regions indicate the $1\sigma$ and $2\sigma$ sample variance of the reconstructed fields. For the ICs, reconstructed bispectra remain consistent with zero within cosmic variance, indicating no significant non-Gaussianity. The resimulated final fields show good agreement with the ground-truth three-point statistics.}
    \label{fig:summary-bispectra}
\end{figure}

For three-point statistics, we compute the reduced bispectrum $Q(k_1,k_2,k_3)$, defined in terms of the bispectrum $B(k_1,k_2,k_3)$ as
\begin{equation}
\label{fgmnpeic:eq:Qk_def}
    Q(k_1,k_2,k_3) =
    \frac{B(k_1,k_2,k_3)}
    {P(k_1)P(k_2) + P(k_2)P(k_3) + P(k_3)P(k_1)} ,
\end{equation}
for two isosceles and one equilateral triangle configuration shown in \autoref{fig:summary-bispectra}. We compute the two- and three-point statistics using the \texttt{Pylians} library~\cite{2018ascl.soft11008V}.

\begin{figure}[htbp]
    \centering
    \includegraphics[width=\linewidth]{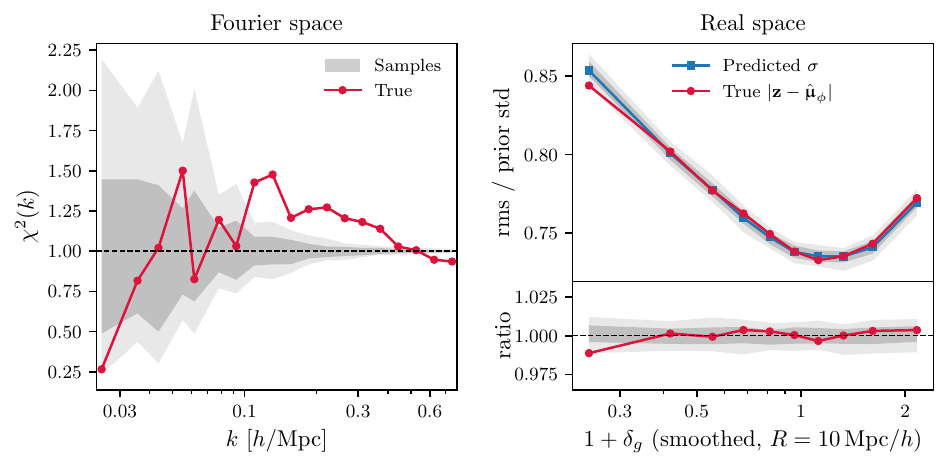}
    \caption{Posterior calibration for the held-out test catalog of \autoref{fig:samples}. \textit{Left:} $\chi^2(k)$, the mean of $(z_{\bmk}-\hat{\mu}_{\bmk})^2/\sigma_{\bmk}^2$ over Hartley (real Fourier) modes in each $k$-shell, where $z_{\bmk}$ and $\hat{\mu}_{\bmk}$ are the modes of the true ICs $\bfz$ and of $\hat{\bfmu}_\phi(\mathcal{G}_{\rm obs})$, and $\sigma_{\bmk}$ is the posterior standard deviation estimated from $10^3$ samples; values above (below) unity indicate over- (under-)confidence. \textit{Right:} predicted posterior standard deviation and true error $|\bfz-\hat{\bfmu}_\phi|$ (rms over voxels, in units of the prior voxel standard deviation) in quantile bins of the galaxy overdensity $\delta_g$ smoothed with a Gaussian kernel of $R=10\,{\rm Mpc}/h$; the lower panel shows their ratio. Gray bands show the $68\%$ and $95\%$ ranges of the same statistics with posterior samples in place of the truth, i.e., the scatter expected for a calibrated posterior, including mode and voxel correlations and the finite number of samples. Over all $1.4\times10^5$ modes with $k<k_{\rm Nyq}$, $68.8\%$ ($95.6\%$) of the true modes lie within the $1\sigma$ ($2\sigma$) posterior intervals.}
    \label{fig:calibration}
\end{figure}

\end{document}